\documentclass[aps,prd,showpacs,twocolumn,10pt,superscriptaddress,floatfix,nofootinbib,longbibliography]{revtex4-1}
\usepackage{amssymb,amsfonts,amsmath,bm,bbm}
\usepackage{graphicx}% Include figure files
\usepackage{dcolumn}% Align table columns on decimal point
\usepackage[%dvipdfm,
colorlinks=true,
linkcolor=blue,  %%
breaklinks=true,
urlcolor=blue,
citecolor=blue]{hyperref}
\usepackage{bbold}
\usepackage{epstopdf}
\usepackage{CJK}
\usepackage{minted}  %%%%
\newcommand{\be}{
\begin{equation}}
\newcommand{\ee}{
\end{equation}}
\newcommand{\bea}{
\begin{eqnarray}}
\newcommand{\eea}{
\end{eqnarray}}
\newcommand{\bal}{
\begin{equation}}
\newcommand{\eal}{
\end{equation}}

\newcommand{\HNUST}{\affiliation{
Hunan Provincial Key Laboratory of Intelligent Sensors and Advanced Sensor Materials, \\ School of Physics and Electronics, Hunan University of Science and Technology, Xiangtan 411201, China}}

\newcommand{\LZU}{\affiliation{
School of Nuclear Science and Technology, 
      Lanzhou University, Lanzhou 730000, China}}

\newcommand{\HBNU}{\affiliation{
Department of Physics and Hebei Advanced Thin Films Laboratory, \\ Hebei Normal University, Shijiazhuang 050024, China}}

\newcommand{\HU}{\affiliation{
School for Theoretical Physics, School of Physics and Electronics, Hunan University, Changsha 410082, China}}

\begin{document}
%\begin{CJK*}{GBK}{}  %\begin{CJK*}{GBK}{song}
%\preprint{APS/123-QED}

\title{Finite-isospin QCD equation of state from a chiral model with asymptotic constraints
%From Pion Condensation to High-Density Asymptotics: A Constrained Chiral Equation of State
%QCD equation of state at finite isospin density from an asymptotically constrained chiral model
%Towards a unified QCD description at finite isospin chemical potential with an improved chiral model
%A chirally invariant effective equation of state connecting pion condensation and high-density QCD
%From Pion Condensation to High-Density Asymptotics: A Constrained Chiral Equation of State
%From pion condensation to high-density asymptotics: A constrained chiral equation of state
%Equation of state and sound velocity of finite-isospin QCD in an extended chiral framework
}

\author{Zhen-Yan Lu}
\email{luzhenyan@hnust.edu.cn}
\HNUST

%\author{Feng-Kun Guo} \email{fkguo@itp.ac.cn}\ITP\UCAS

%\author{Meng-Lin Du} \email{du.ml@uestc.edu.cn}\UESTC

\author{Jin-Bao Wang} \email{wangjinbao@hebtu.edu.cn}\HBNU

\author{Zhi-Hui Guo}
\email{zhguo@hebtu.edu.cn}\HBNU

\author{Ling-Yun Dai}\email{dailingyun@hnu.edu.cn}
\HU

\author{Shu-Peng Wang}
\email{wsp@mail.hnust.edu.cn}
\HNUST\LZU

% Xiong-Hui Cao
% Zhen Fang
% Ze-Rui Liang

\date{\today}

\begin{abstract}
We construct an asymptotically constrained $SU(2)$
chiral model for two-flavor QCD at zero
temperature and finite isospin chemical potential.
The model retains the standard tree-level
$\mathcal{O}(p^2)$ and $\mathcal{O}(p^4)$ chiral
operator structures, with effective coefficients
fixed by the free-quark asymptotic normalization
and the position and height of the leading-order
reference peak in the normalized energy density.
The resulting equation of state preserves the
Silver-Blaze property, the continuous onset of
pion condensation at $\mu_I=m_\pi$, and the leading
dilute-condensate scaling, while recovering
$P/\epsilon\to1/3$ and $c_s^2\to1/3$ asymptotically.
Using pion-sector inputs adopted for the lattice
comparison, the model provides an improved overall
description of the isospin density, energy density,
speed of sound, and polytropic index relative to
leading-order chiral perturbation theory.
In particular, it reproduces the sound-speed
maximum above the conformal value and its
subsequent decrease.
Calculations with near-physical pion-sector inputs
further quantify the sensitivity of these predictions
to the input parameters.
Although not a complete next-to-leading-order chiral
calculation, the ACCM provides a compact phenomenological
framework that captures the principal thermodynamic
features of finite-isospin QCD while respecting the
appropriate low- and high-density limits.
\end{abstract}

\maketitle
%\tableofcontents

%%%%%%%%%%%%%%%%%%%%%%%%%%%%%%%%%%%%%%%%
\section{Introduction}
\label{sec:introduction}

Understanding strongly interacting matter at nonzero density remains
one of the central challenges in quantum chromodynamics (QCD)
\cite{Gross:2022hyw,Brambilla:2014jmp,MUSES:2023hyz,
Adhikari:2024bfa,Bresciani:2025mcu,Chen:2024aom}.
At finite baryon chemical potential, first-principles lattice Monte
Carlo calculations are severely limited by the fermion sign problem
\cite{Cohen:2003kd,Karsch:2001cy,Philipsen:2012nu,Nagata:2021ugx}.
QCD at finite isospin chemical potential $\mu_I$, by contrast, has a
real and nonnegative fermion determinant for degenerate light quarks
and is therefore free from the conventional sign problem, allowing
direct lattice Monte Carlo simulations
\cite{Son:2000xc,Brandt:2017oyy,Mannarelli:2019hgn}. 
Its low-density pion-superfluid phase and
asymptotically dense quark regime also provide
complementary limits for investigating how the
equation of state evolves between different
density scales.

At zero temperature, the ground state remains identical to the QCD vacuum for $\mu_I<m_\pi$ in accordance with the Silver-Blaze property, while at $\mu_I=m_\pi$ charged pions condense and the residual $U(1)_{I_3}$ symmetry is spontaneously broken, leading to a second-order transition into a pion-superfluid phase \cite{Son:2000by,Splittorff:2000mm}. The low-density regime is systematically described by chiral perturbation theory (CHPT)~\cite{Gasser:1983yg,Gasser:1984gg}, which provides a quantitatively successful low-energy realization of QCD, with predictions tested against both phenomenology and lattice calculations for a wide range of observables \cite{Colangelo:2001df,GrillidiCortona:2015jxo,Lu:2020rhp,Lu:2026fhg}. Finite-isospin CHPT has been
developed at leading and next-to-leading orders for the equation of
state and related thermodynamic observables
\cite{Adhikari:2019mdk,Adhikari:2019zaj,Adhikari:2019mlf,
GomezNicola:2022asf,Andersen:2023ivj}, condensates
\cite{Loewe:2005yn,Adhikari:2020ufo,Adhikari:2020qda},
and finite-temperature properties
\cite{Loewe:2002tw,Loewe:2004mu,Adhikari:2020kdn}.
Within its expected low-density regime, CHPT shows good agreement
with lattice calculations \cite{Carignano:2016rvs}. 
Lattice QCD has meanwhile provided increasingly precise information
on the pion-condensation transition and the finite-isospin equation
of state over a broad density range
\cite{Detmold:2012wc,Janssen:2015lda,
Brandt:2017zck,Brandt:2018wkp,Braguta:2019noz,
Brandt:2019hel,Brandt:2021yhc,Brandt:2022fij,
Brandt:2022hwy,Abbott:2023coj,Abbott:2024vhj,Basta:2025svw}.
These calculations reveal nontrivial intermediate-density behavior
in the pressure, energy density, and isospin density. In particular,
the squared speed of sound can rise substantially above the
conformal value $c_s^2=1/3$ before decreasing again at larger
density
\cite{Brandt:2022hwy,Abbott:2023coj}. The intermediate-density regime has also been explored using
Nambu--Jona-Lasinio (NJL) models
\cite{Frank:2003ve,He:2005sp,Xiong:2009zz,Xia:2013caa,
Avancini:2019ego,Lu:2019diy,Lu:2021hvw,Bandyopadhyay:2026anw},
Polyakov-loop-extended NJL models
\cite{Mukherjee:2006hq,Zhang:2006dn},
quark-meson and linear-sigma models
\cite{Mao:2006zr,Wang:2017vis,Ayala:2023cnt},
functional approaches
\cite{Kamikado:2012bt,Brandt:2025tkg,Andersen:2025ezj},
and holographic descriptions
\cite{Cao:2020ske,Kovensky:2024oqx,Chen:2024cxh}.
These complementary approaches provide useful descriptions of pion
condensation and the evolution of thermodynamic properties beyond
the strict low-density regime of CHPT.

A straightforward extrapolation of leading-order CHPT, however,
cannot describe this entire density range. Near
$\mu_I=m_\pi$, LO CHPT correctly reproduces the Silver-Blaze
property, the condensation threshold, and the dilute
pion-superfluid equation of state \cite{Son:2000xc}. At large
$\mu_I$, its pressure and energy density scale only as $\mu_I^2$,
whereas asymptotically dense quark matter exhibits the characteristic
$\mu_I^4$ behavior. Consequently, the normalized energy density
$\epsilon/\epsilon_{\rm SB}$, with $\epsilon_{\rm SB}$ denoting the
Stefan--Boltzmann energy density, vanishes in the formal high-density
limit of LO CHPT~\cite{Carignano:2016rvs}, while the sound velocity
approaches $c_s^2\to 1$ rather than the conformal limit $1/3$~\cite{Abbott:2023coj}. Including the standard NLO corrections leads only to modest quantitative changes and does not resolve this qualitative high-density mismatch~\cite{Andersen:2023ofv}; in particular, the NLO prediction for the sound velocity still approaches $c_s^2\to1$ when formally extrapolated to large $\mu_I$.  
The intermediate-density regime therefore provides a nontrivial
bridge between these two limits. Recent lattice and effective-model
studies have emphasized the pronounced maximum of $c_s^2$ and its
possible connection with changing microscopic degrees of freedom,
BEC--BCS evolution, and the approach toward conformality
\cite{Chiba:2023ftg,Chiba:2024cny,Ayala:2023mms,
Ayala:2024sqm,Lopes:2025rvn,XavierdeAzeredo:2026wlq}.
A useful effective equation of state should therefore preserve the
model-independent low-density chiral structure, reproduce the
relevant intermediate-density response, and recover the correct
asymptotic scaling.

In this work, we construct an
asymptotically constrained $SU(2)$
chiral model (ACCM) for two-flavor
QCD at zero temperature and finite
isospin chemical potential.
Starting from the LO Lagrangian,
we retain the relevant tree-level
structures of the standard
$\mathcal{O}(p^4)$ operator basis
and express the resulting pressure
in terms of the vacuum pion mass
and decay constant.
The four-derivative contribution
supplies the leading quartic
chemical-potential dependence,
whose coefficient is fixed by
the two-flavor free-quark
normalization. The remaining
effective coefficients are fixed
by preserving the position and
height of the normalized
LO energy-density peak evaluated
with the same pion-sector inputs.
Under this prescription, the
coefficients are independent of
the chosen $m_\pi$ and $f_\pi$,
and no separate fit to the
lattice thermodynamic observables
is introduced.

The central test is therefore
whether these constraints generate
the finite-density behavior seen
on the lattice beyond the matched
reference peak. We examine the
isospin density, normalized energy
density, speed of sound, and
polytropic index, all derived
from a common pressure.
Set B supplies the pion-sector
inputs adopted for the lattice
comparison, while Set A provides
the corresponding predictions with
near-physical inputs.
This separation distinguishes
the model's agreement with the
lattice equation of state from
its dependence on the pion-sector
parameters. Particular attention
is paid to the sound-speed maximum
and subsequent decrease, which
are not separately imposed in
the matching.

The ACCM is a phenomenological
construction rather than a
complete NLO CHPT calculation.
The retained tree-level operators
are not supplemented by the
one-loop contributions required
at the same chiral order, and
their effective coefficients
are not identified with standard
renormalized low-energy constants.
Likewise, imposing the leading
free-quark limit does not
reproduce pQCD corrections or
extend the formal convergence
domain of CHPT.
The purpose is to assess whether
a compact equation of state can
retain the low-density chiral
structure, incorporate the leading
asymptotic constraints, and
describe the intervening lattice
thermodynamics.

The remainder of this paper is
organized as follows.
Section~\ref{sec:lo} reviews LO
SU(2) CHPT at finite isospin
density.
Section~\ref{sec:improvement}
presents the ACCM construction,
its thermodynamic properties,
and the matching prescription.
Section~\ref{sec:results}
compares the results with lattice
calculations and pQCD and
examines their pion-input
dependence.
Our conclusions are given in
Sec.~\ref{sec:CONCLUSION}.

%At asymptotically large $\mu_I$, however, the appropriate degrees of freedom are no longer dilute pions but quarks and antiquarks near their Fermi surfaces. The evolution from a pion Bose--Einstein condensate toward a BCS-like paired regime and the weak-coupling description of high-isospin-density QCD have been investigated from several perspectives~\cite{Cohen:2015eia,Cohen:2015soa,Cao:2016ats,Brandt:2019hel,Ivanytskyi:2025cnn,Fujimoto:2023mvc}.
%Perturbative QCD provides the appropriate asymptotic description, with the pressure and energy density scaling as $\mu_I^4$ up to interaction and pairing corrections. Thermodynamic consistency and the extension of perturbative descriptions toward lower quark densities have also been investigated in related cold-quark-matter applications \cite{Graf:2015pyl,Wang:2025lwv}.

\section{Leading-Order SU(2) CHPT
at Finite Isospin Density}
\label{sec:lo}

We first establish the leading-order description of
two-flavor QCD at zero temperature and nonzero isospin
chemical potential. Electromagnetic interactions are
neglected, and the baryon chemical potential is set to
zero. The $\mathcal{O}(p^2)$ SU(2) chiral Lagrangian
is~\cite{Gasser:1983yg}
\begin{equation}
\mathcal{L}_2
=
\frac{f^2}{4}
\operatorname{Tr}
\left(
\nabla_\mu \Sigma^{\dagger} \nabla^\mu \Sigma
\right)
+
\frac{f^2}{4}
\operatorname{Tr}
\left(\chi^{\dagger}\Sigma+\Sigma^{\dagger}\chi
\right),
\label{eq:L2}
\end{equation}
where
$\Sigma=\exp(i\vec{\pi}\cdot\vec{\tau}/f)\in SU(2)$,
$\vec{\pi}$ denotes the pion fields, and
$\vec{\tau}$ are the Pauli matrices.
The parameter $f$ is the pion decay constant in the
two-flavor chiral limit, while $\chi=2B_0\mathcal{M}$ with $\mathcal{M}=\operatorname{diag}(m_u,m_d)$, introduces explicit chiral symmetry breaking.
Here, $B_0$ is related to the chiral condensate.
The covariant derivative is
\begin{equation}
\nabla_\mu \Sigma
=
\partial_\mu \Sigma
-i(v_\mu+a_\mu)\Sigma
+i\Sigma(v_\mu-a_\mu),
\label{eq:covariant_derivative}
\end{equation}
with $v_\mu$ and $a_\mu$ denoting external vector
and axial-vector fields.

The isospin chemical potential is introduced as
a temporal vector source,
\begin{equation}
v_\mu
=
\delta_{\mu0}\frac{\mu_I}{2}\tau_3,
\qquad
a_\mu=0,
\label{eq:isospin_external_field}
\end{equation}
corresponding to
$\mu_u=\mu_I/2$ and $\mu_d=-\mu_I/2$.
We restrict the discussion to $\mu_I\geq0$;
negative $\mu_I$ interchanges the charged-pion
condensates.
At LO, the vacuum pion mass and decay constant
satisfy $m_\pi^2=B_0(m_u+m_d)$ and $f_\pi=f$. 
We express the following LO results in terms of
$m_\pi$ and $f_\pi$. These identifications apply
at this order and do not include the mass and
decay-constant renormalization arising beyond LO.

In the isospin-symmetric limit $m_u=m_d$,
the vector source explicitly reduces
$SU(2)_V$ to its $U(1)_{I_3}$ subgroup.
For unequal diagonal quark masses, the mass
matrix already distinguishes the third
isospin direction, but $U(1)_{I_3}$ remains
an exact symmetry in the absence of
electromagnetic interactions.
The transition considered below is associated
with the spontaneous breaking of this residual
symmetry by a charged-pion condensate.

A homogeneous configuration in the charged-pion
direction can be written as~\cite{Son:2000xc}
\begin{equation}
\overline{\Sigma}(\alpha)
=
\cos\alpha+i\tau_2\sin\alpha,
\label{eq:ground_state_ansatz}
\end{equation}
where the choice of $\tau_2$ fixes an otherwise
arbitrary orientation in the charged-pion plane.
The equilibrium angle is determined by minimizing
the static grand-potential density.
After subtracting its value in the normal
vacuum, one obtains
\begin{equation}
\Omega_2^{\mathrm{st}}(\alpha)
=
-\frac{f_\pi^2\mu_I^2}{2}\sin^2\alpha
-f_\pi^2m_\pi^2(\cos\alpha-1).
\label{eq:Omega2_static}
\end{equation}
The stationarity condition is
\begin{equation}
\frac{\partial\Omega_2^{\mathrm{st}}}{\partial\alpha}
=
f_\pi^2\sin\alpha
\left(
m_\pi^2-\mu_I^2\cos\alpha
\right)
=0.
\label{eq:LO_stationarity}
\end{equation}
The stable solution is therefore
\begin{equation}
\cos\bar{\alpha}
=
\begin{cases}
1,
&
\mu_I\leq m_\pi,
\\[4pt]
\displaystyle
\frac{m_\pi^2}{\mu_I^2},
&
\mu_I>m_\pi.
\end{cases}
\label{eq:LO_ground_state}
\end{equation}

Below the threshold, $\bar{\alpha}=0$ and the
ground state remains the normal vacuum.
The vacuum-subtracted thermodynamic observables
are independent of $\mu_I$ in this region,
as required by the zero-temperature
Silver-Blaze property.
For $\mu_I>m_\pi$, a nonzero
$\sin\bar{\alpha}$ develops continuously,
signaling charged-pion condensation and
spontaneous breaking of $U(1)_{I_3}$.

The order of the transition follows directly
from the expansion around $\alpha=0$,
\begin{align}
\Omega_2^{\mathrm{st}}(\alpha)
={}&
\frac{f_\pi^2}{2}
\left(m_\pi^2-\mu_I^2\right)\alpha^2
\nonumber\\
&+
\frac{f_\pi^2}{24}
\left(4\mu_I^2-m_\pi^2\right)\alpha^4
+\mathcal{O}(\alpha^6).
\label{eq:LO_Landau_expansion}
\end{align}
At $\mu_I=m_\pi$, the quadratic coefficient
vanishes while the quartic coefficient remains
positive. The LO transition is consequently
second order, with
$\bar{\alpha}\propto(\mu_I-m_\pi)^{1/2}$
immediately above the critical point
$\mu_I^c=m_\pi$.

The pressure is obtained by evaluating the
negative grand potential at its minimum.
Introducing $r\equiv m_\pi^2/\mu_I^2$, we find
\begin{equation}
P_{\mathrm{LO}}
=
\begin{cases}
0,
&
\mu_I\leq m_\pi,
\\[6pt]
\displaystyle
\frac{f_\pi^2\mu_I^2}{2}(1-r)^2,
&
\mu_I>m_\pi.
\end{cases}
\label{eq:P2}
\end{equation}
The corresponding isospin density is
\begin{equation}
n_{I,\mathrm{LO}}
=
\frac{dP_{\mathrm{LO}}}{d\mu_I}
=
\begin{cases}
0,
&
\mu_I\leq m_\pi,
\\[6pt]
\displaystyle
f_\pi^2\mu_I(1-r^2),
&
\mu_I>m_\pi.
\end{cases}
\label{eq:nI2}
\end{equation}
Using the zero-temperature thermodynamic
identity $\epsilon=\mu_I n_I-P$ gives
\begin{equation}
\epsilon_{\mathrm{LO}}
=
\begin{cases}
0,
&
\mu_I\leq m_\pi,
\\[6pt]
\displaystyle
\frac{f_\pi^2\mu_I^2}{2}
\left(1+2r-3r^2\right),
&
\mu_I>m_\pi.
\end{cases}
\label{eq:epsilon2}
\end{equation}
These expressions describe the same
vacuum-subtracted equation of state and
vanish continuously at the condensation
threshold.

The LO theory thus provides a consistent
description of the onset and leading
low-density thermodynamics.
Its extrapolation to large chemical
potential, however, has a different scaling
from that of relativistic quark matter:
\begin{equation}
P_{\mathrm{LO}}
\sim\epsilon_{\mathrm{LO}}
\sim\frac{f_\pi^2\mu_I^2}{2},
\quad
n_{I,\mathrm{LO}}\sim f_\pi^2\mu_I,
\quad
\mu_I\gg m_\pi.
\label{eq:LO_asymptotic_scaling}
\end{equation}
For two massless, noninteracting quark flavors with
$\mu_u=\mu_I/2$ and $\mu_d=-\mu_I/2$, the Stefan--Boltzmann
energy density is~\cite{Xia:2013caa}
\begin{equation}
\epsilon_{\mathrm{SB}}
=
\frac{N_c}{4\pi^2}\left(\mu_u^4+\mu_d^4\right)
=
\frac{3\mu_I^4}{32\pi^2},
\label{eq:matching_reference_normalization}
\end{equation}
where $N_c=3$.
Consequently,
\begin{equation}
\frac{\epsilon_{\mathrm{LO}}}
     {\epsilon_{\mathrm{SB}}}
\sim
\frac{16\pi^2f_\pi^2}{3\mu_I^2}
\longrightarrow0.
\label{eq:LO_asymptotic_ratio}
\end{equation}
The same vanishing limit follows if the
alternative reference normalization
$\epsilon_{\mathrm{ref}}
=16\epsilon_{\mathrm{SB}}$~\cite{Graf:2015pyl} is used.

This mismatch concerns an extrapolation
beyond the low-energy domain of LO CHPT;
it does not invalidate its description
near the condensation threshold.
It nevertheless identifies the limitation
that the construction in the following
section is designed to address:
retaining the low-density pion-condensation
structure while incorporating the leading
quartic scaling and free-quark normalization
required at asymptotically large
isospin chemical potential.

\section{Chiral Construction and Matching of the ACCM}
\label{sec:improvement}

The LO description reproduces the onset and leading
low-density thermodynamics of pion condensation, but
its extrapolation does not possess the quartic
chemical-potential dependence required at high density.
We construct the ACCM by retaining the relevant
tree-level structures of the
$\mathcal{O}(p^4)$ chiral Lagrangian and determining
their effective coefficients from low-density
reference conditions and the free-quark asymptotic
normalization.

The construction has two distinct ingredients.
The chiral operator basis constrains the functional
dependence on the chemical potential and pion-sector
inputs, while the matching prescription fixes the
coefficients entering the resulting equation of
state. The model is not a complete NLO chiral
calculation, since the one-loop contributions
generated by $\mathcal{L}_2$ are not included.

\subsection{Tree-level construction}
\label{subsec:construction}

For a homogeneous charged-pion background with
vanishing external field strengths, the relevant
tree-level operator structures can be written
as~\cite{Gerber:1988tt,Adhikari:2019zaj}
\begin{align}
\mathcal{L}_4^{\rm eff}
={}&
\frac{\ell_1^{\rm eff}}{4}
\left(
\operatorname{Tr}
\left[
\nabla_\mu \Sigma^{\dagger}\nabla^\mu \Sigma
\right]
\right)^2
\nonumber\\
&+
\frac{\ell_2^{\rm eff}}{4}
\operatorname{Tr}
\left[
\nabla_\mu \Sigma^{\dagger}\nabla_\nu \Sigma
\right]
\operatorname{Tr}
\left[
\nabla^\mu \Sigma^{\dagger}\nabla^\nu \Sigma
\right]
\nonumber\\
&+
\frac{\ell_3^{\rm eff}+\ell_4^{\rm eff}}{16}
\left(
\operatorname{Tr}
\left[
\chi^{\dagger} \Sigma+\Sigma^{\dagger}\chi
\right]
\right)^2
\nonumber\\
&+
\frac{\ell_4^{\rm eff}}{8}
\operatorname{Tr}
\left[
\nabla_\mu \Sigma^{\dagger}\nabla^\mu \Sigma
\right]
\operatorname{Tr}
\left[
\chi^{\dagger} \Sigma+\Sigma^{\dagger}\chi
\right].
\label{eq:L4_tree_matrix_source}
\end{align}
Only the structures contributing to the present
background are displayed. Terms involving external
field strengths vanish, and source-only contact
terms cancel in the vacuum subtraction.
For a real diagonal quark mass matrix, the
$\ell_7$ operator also vanishes on the
charged-pion ansatz of
Eq.~\eqref{eq:ground_state_ansatz}.

The superscript ``eff'' emphasizes that the
coefficients are phenomenological matching
parameters. In a complete
$\mathcal{O}(p^4)$ calculation, the tree terms
must be combined with one-loop contributions
from $\mathcal{L}_2$ to obtain renormalized,
scale-independent observables.
The coefficients used here are consequently
not identified with the standard renormalized
couplings $\ell_i^r(\Lambda)$ or the
scale-independent parameters $\bar{\ell}_i$.

Defining
\begin{equation}
M^2=B_0(m_u+m_d),
\qquad
\lambda_{12}
\equiv
\ell_1^{\rm eff}+\ell_2^{\rm eff},
\label{eq:lambda12}
\end{equation}
the static contribution on the homogeneous
charged-pion background becomes
\begin{align}
\mathcal{L}_4^{\rm st}
={}&
\lambda_{12}\mu_I^4\sin^4\alpha
\nonumber\\
&+
\ell_4^{\rm eff}M^2\mu_I^2
\cos\alpha\sin^2\alpha
\nonumber\\
&+
\left(
\ell_3^{\rm eff}+\ell_4^{\rm eff}
\right)
M^4\cos^2\alpha.
\label{eq:L4_static}
\end{align}
The temporal covariant derivative supplies the
quartic chemical-potential dependence through
the first term, while the remaining terms
couple the chemical potential to explicit
chiral symmetry breaking.

To express the equation of state in terms of
the vacuum pion inputs, we distinguish
$f$ and $M$ from $f_\pi$ and $m_\pi$.
Here $m_\pi$ denotes the zero-density
charged-pion mass in the absence of
electromagnetic interactions.
In the operator basis of
Eq.~\eqref{eq:L4_tree_matrix_source},
the tree-level relations at the retained
order are
\begin{align}
m_\pi^2
&=
M^2
\left(
1+
2\ell_3^{\rm eff}\frac{M^2}{f^2}
\right),
\label{eq:tree_mass_relation}
\\
f_\pi^2
&=
f^2+2\ell_4^{\rm eff}M^2.
\label{eq:tree_decay_relation}
\end{align}
These relations omit loop contributions
and are used as tree-level parameter
redefinitions within the present construction,
rather than as the full NLO vacuum
matching formulas.

Their perturbative inverses are
\begin{align}
M^2
&=
m_\pi^2
\left(
1-
2\ell_3^{\rm eff}
\frac{m_\pi^2}{f_\pi^2}
\right),
\label{eq:inverse_tree_mass}
\\
f^2
&=
f_\pi^2-2\ell_4^{\rm eff}m_\pi^2,
\label{eq:inverse_tree_decay}
\end{align}
where terms beyond the retained tree-level
order are omitted.
These substitutions must be made in the
LO contribution as well as in
$\mathcal{L}_4^{\rm st}$.
In particular, the vacuum-subtracted
LO static Lagrangian is
\begin{equation}
\mathcal{L}_{2,\rm sub}^{\rm st}
=
\frac{f^2\mu_I^2}{2}\sin^2\alpha
+
f^2M^2(\cos\alpha-1).
\label{eq:L2_static_subtracted}
\end{equation}
Its re-expression in terms of
$m_\pi$ and $f_\pi$ generates additional
contributions at the same order as
$\mathcal{L}_4^{\rm st}$.

The equilibrium pressure is expanded
consistently through the retained order.
Writing the stationary angle as
$\bar{\alpha}=\alpha_0+\delta\alpha$,
the term linear in $\delta\alpha$
from the LO pressure vanishes because
$\alpha_0$ is its stationary point.
Thus, the corrections can be evaluated
at
\begin{equation}
\cos\alpha_0=r,
\qquad
r\equiv\frac{m_\pi^2}{\mu_I^2},
\qquad
\mu_I>m_\pi.
\label{eq:LO_angle_improvement}
\end{equation}
An unexpanded minimization of the
tree-level sum would instead retain
selected contributions beyond the
specified truncation and is not used here.

At this stationary point, the parameter
redefinitions in
Eqs.~\eqref{eq:inverse_tree_mass}
and \eqref{eq:inverse_tree_decay}
produce the correction
\begin{align}
\delta P_2
={}&
-\ell_4^{\rm eff}m_\pi^2\mu_I^2
(1-r^2)
\nonumber\\
&-
2\left(
\ell_3^{\rm eff}+\ell_4^{\rm eff}
\right)m_\pi^4(r-1).
\label{eq:LO_parameter_shift_pressure}
\end{align}
Combining this contribution with the
vacuum-subtracted
$\mathcal{L}_4^{\rm st}$
gives the compact expression
\begin{align}
\mathcal{P}(\mu_I)
={}&
(1-r)^2
\bigg[
\frac{f_\pi^2\mu_I^2}{2}
\nonumber\\
&+
\mu_I^4
\left\{
\lambda_{12}(1+r)^2
+\ell_3^{\rm eff}r^2
-\ell_4^{\rm eff}r
\right\}
\bigg].
\label{eq:P_improved}
\end{align}
The ACCM equation of state is defined by
\begin{equation}
P_{\rm ACCM}(\mu_I)
=
\begin{cases}
0,
&
\mu_I\leq m_\pi,
\\[4pt]
\mathcal{P}(\mu_I),
&
\mu_I>m_\pi.
\end{cases}
\label{eq:P_improved_piecewise}
\end{equation}
The factorized form in
Eq.~\eqref{eq:P_improved} follows from
the operator contributions together
with the consistent parameter
redefinitions; it is not introduced
as an additional multiplicative
interpolation function.

\subsection{Thermodynamics and threshold behavior}
\label{subsec:thermodynamics}

All thermodynamic observables are
derived from
Eq.~\eqref{eq:P_improved_piecewise}.
For $\mu_I>m_\pi$, differentiation
gives
\begin{align}
n_{I,\rm ACCM}
={}&
f_\pi^2\mu_I(1-r^2)
+
4\lambda_{12}\mu_I^3(1-r^4)
\nonumber\\
&+
4\ell_3^{\rm eff}\mu_I^3r^3(1-r)
\nonumber\\
&-
2\ell_4^{\rm eff}\mu_I^3r(1-r^2).
\label{eq:nI_improved}
\end{align}
The zero-temperature identity
$\epsilon=\mu_I n_I-P$
then yields
\begin{align}
\epsilon_{\rm ACCM}
={}&
\frac{f_\pi^2\mu_I^2}{2}
(1+2r-3r^2)
\nonumber\\
&+
\lambda_{12}\mu_I^4
(3+2r^2-5r^4)
\nonumber\\
&+
\ell_3^{\rm eff}m_\pi^4
(-1+6r-5r^2)
\nonumber\\
&-
\ell_4^{\rm eff}m_\pi^2\mu_I^2
(1+2r-3r^2).
\label{eq:epsilon_improved}
\end{align}
Below threshold,
$n_{I,\rm ACCM}=\epsilon_{\rm ACCM}=0$.
Thermodynamic consistency is therefore
maintained by deriving the density
and energy density from a common
pressure, rather than matching these
quantities independently.

The factor $(1-r)^2$ ensures that
both the pressure and its first
derivative vanish at
$\mu_I=m_\pi$.
For
$\delta\mu_I=\mu_I-m_\pi>0$,
the threshold expansion is
\begin{align}
P_{\rm ACCM}
&=
2\mathcal{C}_{\rm BEC}
(\delta\mu_I)^2
+
\mathcal{O}\!\left((\delta\mu_I)^3\right),
\label{eq:P_threshold}
\\
n_{I,\rm ACCM}
&=
4\mathcal{C}_{\rm BEC}
\delta\mu_I
+
\mathcal{O}\!\left((\delta\mu_I)^2\right),
\label{eq:nI_threshold}
\end{align}
where
\begin{equation}
\mathcal{C}_{\rm BEC}
=
f_\pi^2
+
2m_\pi^2
\left(
4\lambda_{12}
+\ell_3^{\rm eff}
-\ell_4^{\rm eff}
\right).
\label{eq:C_BEC}
\end{equation}
For $\mathcal{C}_{\rm BEC}>0$,
the condensed branch has positive
susceptibility immediately above
threshold and retains the continuous
onset and leading dilute-BEC
scaling.
The normal branch in
Eq.~\eqref{eq:P_improved_piecewise}
also preserves the zero-temperature
Silver-Blaze property.

The threshold condition alone does
not establish stability at all
chemical potentials.
The density, susceptibility, and
speed of sound must additionally be
checked over the interval in which
the model is applied.
These checks are included in the
numerical analysis below.

\subsection{Asymptotic and peak matching}
\label{subsec:matching}

At large isospin chemical potential, Eqs.~\eqref{eq:P_improved}
and \eqref{eq:epsilon_improved} yield
\begin{align}
P_{\rm ACCM}
={}&
\lambda_{12}\mu_I^4
+
\left(
\frac{f_\pi^2}{2}-\ell_4^{\rm eff}m_\pi^2
\right)\mu_I^2
+\mathcal{O}(\mu_I^0),
\label{eq:P_high}
\\
\epsilon_{\rm ACCM}
={}&
3\lambda_{12}\mu_I^4
+
\left(
\frac{f_\pi^2}{2}-\ell_4^{\rm eff}m_\pi^2
\right)\mu_I^2
+\mathcal{O}(\mu_I^0).
\label{eq:epsilon_high}
\end{align}
The relative factors of three and one in the quartic and quadratic
terms follow from the zero-temperature identity
$\epsilon=\mu_I\,dP/d\mu_I-P$. For $\lambda_{12}>0$, the quartic
term gives $P/\epsilon\to 1/3$ and
$c_s^2=dP/d\epsilon\to 1/3$.

We use $\epsilon_{\mathrm{SB}}$ both to normalize the energy density
and to fix the coefficient of its leading asymptotic term. The
condition
\begin{equation}
\lim_{\mu_I\to\infty}
\frac{\epsilon_{\rm ACCM}}{\epsilon_{\mathrm{SB}}}
=
32\pi^2\lambda_{12}
=
1
\label{eq:asymptotic_matching}
\end{equation}
gives
\begin{equation}
\lambda_{12}=\frac{1}{32\pi^2}.
\label{eq:lambda12_constraint}
\end{equation}
This choice also reproduces the leading Stefan--Boltzmann terms
in the pressure and in the isospin density,
$n_I=dP/d\mu_I\sim\mu_I^3/(8\pi^2)$. The matching fixes the leading
free-quark coefficient. At finite $\mu_I$, perturbative corrections
to this limit depend on the running coupling.

Introducing $\mathcal{R}(r)\equiv\epsilon_{\rm ACCM}/\epsilon_{\rm SB}$, 
we obtain
\begin{align}
\mathcal{R}(r)
=
\frac{32\pi^2}{3}
\bigg[
&
\frac{f_\pi^2}{2m_\pi^2}
r(1+2r-3r^2)
\nonumber\\
&+
\lambda_{12}(3+2r^2-5r^4)
\nonumber\\
&+
\ell_3^{\rm eff}
r^2(-1+6r-5r^2)
\nonumber\\
&-
\ell_4^{\rm eff}
r(1+2r-3r^2)
\bigg].
\label{eq:ratio_explicit}
\end{align}
The remaining coefficients are
determined by specifying both a
peak position and a peak height.
For
$r_p=m_\pi^2/(\mu_I^p)^2$,
the matching conditions are
\begin{equation}
\mathcal{R}(r_p)=\mathcal{R}_p,
\qquad
\mathcal{R}'(r_p)=0.
\label{eq:peak_conditions}
\end{equation}
The stationary point must also
satisfy $\mathcal{R}''(r_p)<0$
to represent a local maximum.
Since $r$ is a monotonic function
of $\mu_I$, this curvature condition
is equivalent to the corresponding
maximum condition in $\mu_I$.

Writing
\begin{equation}
\mathcal{R}(r)
=
\frac{32\pi^2}{3}
\left[
g_0(r)
+\ell_3^{\rm eff}g_3(r)
+\ell_4^{\rm eff}g_4(r)
\right],
\end{equation}
with
\begin{align}
g_0(r)
={}&
\frac{f_\pi^2}{2m_\pi^2}
r(1+2r-3r^2)
\nonumber\\
&+
\lambda_{12}(3+2r^2-5r^4),
\\
g_3(r)
={}&
r^2(-1+6r-5r^2),
\\
g_4(r)
={}&
-r(1+2r-3r^2),
\end{align}
the two conditions become
\begin{equation}
\begin{pmatrix}
g_3(r_p) & g_4(r_p)
\\
g_3'(r_p) & g_4'(r_p)
\end{pmatrix}
\begin{pmatrix}
\ell_3^{\rm eff}
\\
\ell_4^{\rm eff}
\end{pmatrix}
=
\begin{pmatrix}
\dfrac{3\mathcal{R}_p}{32\pi^2}-g_0(r_p)
\\[2mm]
-g_0'(r_p)
\end{pmatrix}.
\label{eq:matching_linear_system}
\end{equation}
The solution is unique provided
\begin{align}
\mathcal{D}(r_p)
&\equiv
g_3(r_p)g_4'(r_p)
-g_4(r_p)g_3'(r_p)
\nonumber\\
&=
r_p^2(1-r_p)^2
\left(15r_p^2+10r_p-1\right)
\neq0.
\label{eq:matching_determinant}
\end{align}
We fix the remaining two coefficients by matching the position and
height of the peak in $\epsilon_{\rm LO}/\epsilon_{\rm SB}$,
evaluated with the same $m_\pi$ and $f_\pi$ as in the ACCM.
This prescription uses only the LO reference curve and requires
no fit to lattice data. The target peak position is
\begin{equation}
r_p%=\frac{2+\sqrt{13}}{9}
\simeq 0.62284,
\qquad
\frac{\mu_I^p}{m_\pi}
=
\sqrt{\sqrt{13}-2}
\simeq1.26710,
\label{eq:matching_LO_peak_position}
\end{equation}
and the target height is
\begin{equation}
\mathcal{R}_p
=
\frac{32\pi^2}{3}
\frac{f_\pi^2}{2m_\pi^2}
r_p(1+2r_p-3r_p^2).
\label{eq:matching_LO_peak_height}
\end{equation}
The determinant in
Eq.~\eqref{eq:matching_determinant}
is nonzero at this value of $r_p$.

An important consequence is that
the pion-input dependence cancels
from the equations determining
the effective coefficients.
Indeed, defining
\begin{equation}
h(r)=3+2r^2-5r^4,
\end{equation}
the matching conditions reduce to
\begin{align}
\lambda_{12}h(r_p)
+\ell_3^{\rm eff}g_3(r_p)
+\ell_4^{\rm eff}g_4(r_p)
&=0,
\nonumber\\
\lambda_{12}h'(r_p)
+\ell_3^{\rm eff}g_3'(r_p)
+\ell_4^{\rm eff}g_4'(r_p)
&=0.
\label{eq:LO_peak_preserving_matching}
\end{align}
Their analytic solution is
\begin{align}
\ell_3^{\rm eff}
&=
\frac{68+12\sqrt{13}}{43}
\lambda_{12},
\label{eq:ell3_analytic_matching}
\\
\ell_4^{\rm eff}
&=
\frac{-542+218\sqrt{13}}{43}
\lambda_{12}.
\label{eq:ell4_analytic_matching}
\end{align}
Together with
Eq.~\eqref{eq:lambda12_constraint},
these expressions give
\begin{align}
\lambda_{12}
&\simeq3.16629\times10^{-3},
\nonumber\\
\ell_3^{\rm eff}
&\simeq8.19307\times10^{-3},
\nonumber\\
\ell_4^{\rm eff}
&\simeq1.79676\times10^{-2}.
\label{eq:effective_matching_coefficients}
\end{align}

The same effective coefficients apply to the two pion-input
choices considered in this work because each choice defines
its LO target using the pion inputs adopted in the
corresponding ACCM calculation. The normalized peak height scales as
$f_\pi^2/m_\pi^2$, and the peak position in physical units
scales as $m_\pi$. This cancellation of the pion-input
dependence is specific to the chosen matching prescription.
Effects from omitted loops, higher-order operators, and the
choice of matching conditions remain sources of theoretical
uncertainty.

The Stefan--Boltzmann limit and the LO peak supply the three
matching conditions. Lattice comparisons probe the resulting
finite-density equation of state, particularly the evolution
away from the matched peak. The speed of sound and polytropic
index provide additional tests of the temperature-zero
equation of state and are calculated from the same pressure
with the matched coefficients. The chiral expansion motivates
the low-density form of the model. At larger $\mu_I$, the
resulting equation of state is a phenomenological
extrapolation constrained by the leading Stefan--Boltzmann
behavior.

%%%%%%%%%%%%%%%%%%%%%%%%%%%%
\section{Results and Discussion}
\label{sec:results}

We consider two sets of pion-sector inputs in the numerical
analysis, as summarized in Table~\ref{table:parameter}.
Set A employs near-physical pion parameters, whereas Set B
is adopted for comparison with the lattice-QCD equation of
state of Ref.~\cite{Abbott:2023coj}.
Both calculations employ the effective coefficients in
Eq.~\eqref{eq:effective_matching_coefficients}, determined
by the matching prescription in Sec.~\ref{subsec:matching}.
Throughout this work, the labels A and B refer to the
parameter sets specified in Table~\ref{table:parameter}.

\begin{table}[t]
\caption{\label{table:parameter}
Pion-sector inputs used in the numerical analysis.
The pion decay constant is given in the convention in which
its physical value is approximately $92~\mathrm{MeV}$.}
\begin{ruledtabular}
\begin{tabular}{ccc}
Parameter set & $m_\pi$ (MeV) & $f_\pi$ (MeV) \\
\hline
A & $134.8 \pm 0.3$ & $92.32 \pm 0.10$ \\
B & $170.00$        & $93.34$
\end{tabular}
\end{ruledtabular}
\end{table}

Throughout this section, the dimensionless isospin chemical
potential $x=\mu_I/m_\pi$ is defined using the pion mass
of the corresponding parameter set. Equal values of $x$
therefore correspond to different values of $\mu_I$ in
physical units. This normalization aligns the onset of
pion condensation at $x=1$, while the different values
of $f_\pi/m_\pi$ contribute to the separation between
the two predictions. The comparison thus isolates the
sensitivity of the results to the pion-sector inputs
with the effective matching coefficients held fixed.

For comparison in the high-density regime, we also calculate
the thermodynamic observables within perturbative QCD (pQCD)
at $\mathcal{O}(\alpha_s)$, following the finite-isospin
formulation of Ref.~\cite{Graf:2015pyl}.
To maintain consistency with the two-flavor framework
adopted in this work, we restrict the calculation to
the up and down quark contributions.
Specifically, we employ the perturbative thermodynamic
potential of two-flavor quark matter given in
Ref.~\cite{Wang:2025lwv}, without the additional
low-density correction introduced therein, and impose
$\mu_u=-\mu_d=\mu_I/2$.
The resulting pQCD equation of state provides a
high-density reference against which the behavior
of the ACCM can be assessed.

\subsection{Isospin density and energy density}

\begin{figure}[bt]
\centering
\includegraphics[width=0.48\textwidth]{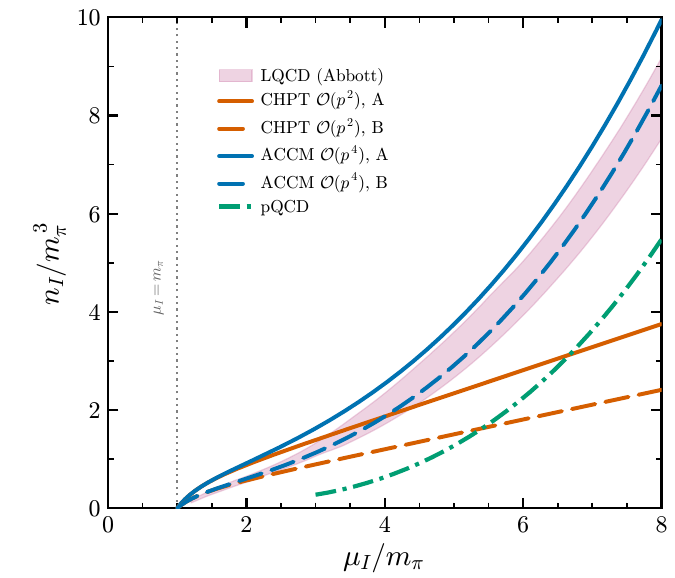}
\caption{Normalized isospin density $n_I/m_\pi^3$ as a function
of $\mu_I/m_\pi$. Orange and blue curves correspond to LO
$\chi$PT and the ACCM, respectively. Solid and dashed curves
denote Sets A and B, respectively. The shaded band represents
the lattice-QCD results of Ref.~\cite{Abbott:2023coj}, and the
green dash-dotted curve denotes the pQCD result. The vertical
dotted line marks the onset of pion condensation at
$\mu_I=m_\pi$.}
\label{fig:nImp3}
\end{figure}

Immediately above the onset of pion condensation, LO $\chi$PT
and the ACCM give similar isospin densities for each input set.
As $x=\mu_I/m_\pi$ increases, the ACCM Set B curve follows the
increasing slope of the lattice-QCD density in
Fig.~\ref{fig:nImp3}. The LO curve evaluated with the same
pion-sector inputs rises more slowly and increasingly
underestimates the lattice density. At $x=4$, the Set B
predictions for $n_I/m_\pi^3$ are $1.20$ at LO and $1.87$ in
the ACCM. At $x=8$, the corresponding values are $2.41$ and
$8.61$, with the ACCM result lying within the plotted lattice
band.

The different rates of growth follow from the dependence of
the pressure on $\mu_I$ through $n_I=dP/d\mu_I$. At LO,
\begin{equation}
\frac{n_{I,\mathrm{LO}}}{m_\pi^3}
=
\left(\frac{f_\pi}{m_\pi}\right)^2
x\left(1-\frac{1}{x^4}\right),
\qquad x\geq 1.
\label{eq:LO_density_results}
\end{equation}
The LO density grows linearly at large $x$. Differentiating
the ACCM pressure and using Eq.~\eqref{eq:lambda12_constraint}
gives
\begin{align}
\frac{n_{I,\mathrm{ACCM}}}{m_\pi^3}
={}&
\frac{x^3}{8\pi^2}
+
\left[
\left(\frac{f_\pi}{m_\pi}\right)^2
-2\ell_4^{\mathrm{eff}}
\right]x
+\mathcal{O}(x^{-3}).
\label{eq:ACCM_density_asymptotic}
\end{align}
The leading cubic term is fixed by the Stefan--Boltzmann
matching and accounts for the steeper rise of the ACCM
density. The subleading linear term remains sizable at the
upper end of the plotted range. For Set B at $x=8$, the cubic
term gives $6.48$, compared with $8.61$ from the full ACCM
expression. The lattice comparison therefore remains sensitive
to subleading terms even at the largest $x$ shown. Over most
of the plotted interval common to the lattice and pQCD results,
the pQCD density lies below the lattice band.

\begin{figure}[bt]
\centering
\includegraphics[width=0.48\textwidth]{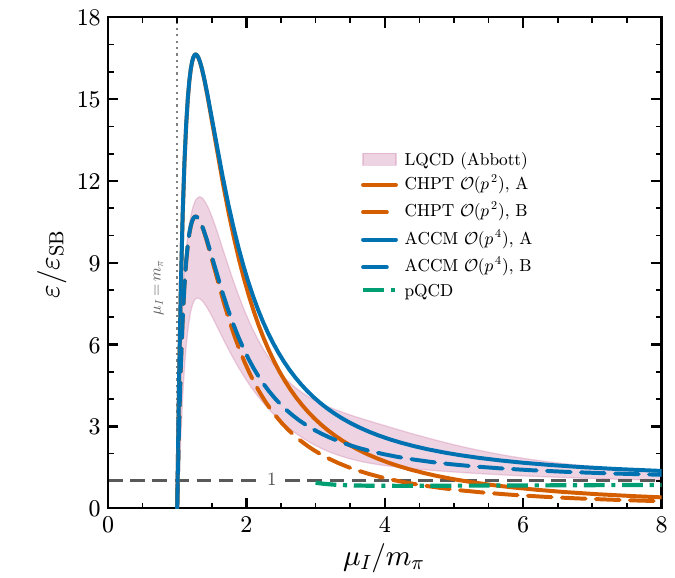}
\caption{Vacuum-subtracted energy density $\epsilon$ normalized
to the Stefan--Boltzmann energy density of massless,
noninteracting quarks,
$\epsilon_{\mathrm{SB}}=3\mu_I^4/(32\pi^2)$, as a function of
$\mu_I/m_\pi$. The curves and the lattice-QCD band follow the
conventions of Fig.~\ref{fig:nImp3}. The vertical dotted line
marks the onset of pion condensation at $\mu_I=m_\pi$. The
horizontal gray dashed line marks
$\epsilon/\epsilon_{\mathrm{SB}}=1$.}
\label{fig:EEsb}
\end{figure}

At fixed $x$, the terms proportional to the matched effective
coefficients are identical for Sets A and B. The separation
between the two ACCM curves therefore follows from the
$(f_\pi/m_\pi)^2$ dependence of the LO term in
Eq.~\eqref{eq:LO_density_results}. The larger value of this
ratio in Set A raises the normalized density throughout the
condensed phase. The normalized energy density $\epsilon/\epsilon_{\mathrm{SB}}$
in Fig.~\ref{fig:EEsb} rises rapidly above the onset of pion
condensation and reaches a maximum within the condensed phase.
Beyond the maximum, the ratio decreases because $\epsilon$
grows more slowly than $\epsilon_{\mathrm{SB}}\propto\mu_I^4$.
The energy density itself continues to increase, as follows
from $d\epsilon/d\mu_I=\mu_I\,dn_I/d\mu_I$ and the positive
slope of $n_I$ in Fig.~\ref{fig:nImp3}.

The matching prescription fixes the ACCM peak at the LO
position $x_p\simeq1.26710$ given by
Eq.~\eqref{eq:matching_LO_peak_position}. The matched peak
heights are $16.637\pm0.082$ for Set A and $10.693$ for Set B.
Their difference follows from the $(f_\pi/m_\pi)^2$ dependence
of the LO peak height in Eq.~\eqref{eq:matching_LO_peak_height}.
The quoted uncertainty for Set A is obtained by propagating
the uncertainties in $m_\pi$ and $f_\pi$ independently.

For Set B, the ACCM curve in Fig.~\ref{fig:EEsb} lies within
the lattice-QCD band near the peak and over much of the
interval beyond it. The LO $\chi$PT prediction evaluated with
the same pion-sector inputs decreases more rapidly and falls
below the lattice band. At $x=8$, the ACCM and LO predictions
for $\epsilon/\epsilon_{\mathrm{SB}}$ are $1.23$ and $0.256$,
respectively. Since the peak position and height are fixed by
matching to the LO result, agreement with the lattice results
beyond the peak tests the finite-density dependence predicted
by the ACCM. Together, the density and energy-density
comparisons probe the slope of the pressure, $dP/d\mu_I$,
and the combination $\mu_I\,dP/d\mu_I-P$.

At large $x$, the LO energy-density ratio decreases as
$x^{-2}$, while the ACCM approaches the Stefan--Boltzmann
value of unity imposed by Eq.~\eqref{eq:asymptotic_matching}.
For both input sets, the quadratic term in
Eq.~\eqref{eq:epsilon_high} gives a positive $x^{-2}$
correction, so the ACCM ratio approaches unity from above.
The pQCD curve lies below the lattice band over much of the
plotted interval common to the two results.

\subsection{Speed of sound}

\begin{figure}[bt]
\centering
\includegraphics[width=0.48\textwidth]{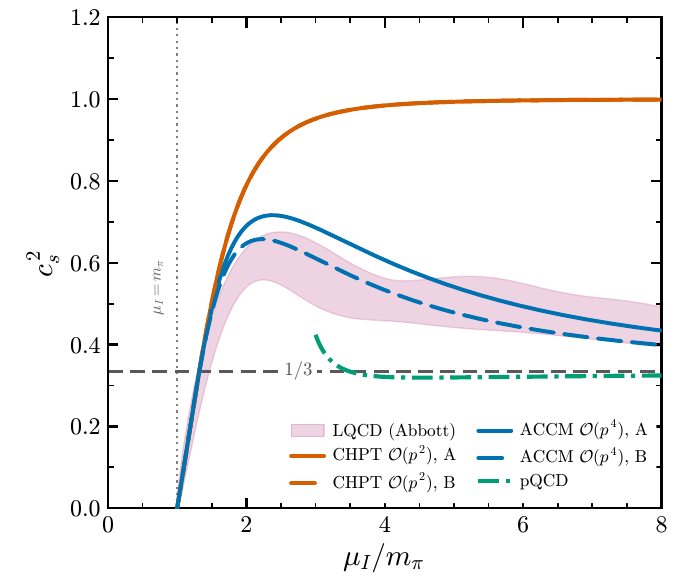}
\caption{Squared speed of sound $c_s^2$ as a function of
$\mu_I/m_\pi$. Orange and blue curves correspond to LO $\chi$PT
and the ACCM, respectively. Solid and dashed curves denote Sets A
and B, respectively. The LO results for the two sets coincide.
The shaded band represents the lattice-QCD results of
Ref.~\cite{Abbott:2023coj}, and the green dash-dotted curve denotes
the pQCD result. The horizontal gray dashed line marks the conformal
value $c_s^2=1/3$. The vertical dotted line marks the onset of pion
condensation at $\mu_I=m_\pi$.}
\label{fig:cs2}
\end{figure}

At zero temperature, the squared speed of sound is
\begin{equation}
c_s^2
=
\frac{dP}{d\epsilon}
=
\frac{n_I}{\mu_I\chi_I},
\qquad
\chi_I\equiv\frac{dn_I}{d\mu_I}
=\frac{d^2P}{d\mu_I^2},
\label{eq:sound_speed}
\end{equation}
where $\chi_I$ is the isospin susceptibility%
~\cite{Lu:2019diy,gao2026Meson}. The speed of sound therefore
probes the curvature of the pressure, in addition to its
slope, which determines the density.

The speed of sound in Fig.~\ref{fig:cs2} rises from zero on the
condensed side of the threshold in both LO $\chi$PT and the
ACCM. At larger $x=\mu_I/m_\pi$, the LO result continues to
increase, whereas the ACCM curves reach a maximum and then
decrease. For the central inputs of Sets A and B, the ACCM
maxima are
\begin{align}
\left(
\frac{\mu_I^{\rm max}}{m_\pi},c_{s,\rm max}^2
\right)_{\!A}
&\simeq (2.38,\,0.716),
\nonumber\\
\left(
\frac{\mu_I^{\rm max}}{m_\pi},c_{s,\rm max}^2
\right)_{\!B}
&\simeq (2.23,\,0.658).
\label{eq:cs2_maxima}
\end{align}
Both maxima lie above the conformal value $1/3$ and below
the causal bound $c_s^2=1$.

With Set B, the ACCM captures the broad enhancement and
subsequent decrease of the lattice-QCD speed of sound. The
difference from LO $\chi$PT evaluated with the same inputs
is particularly clear beyond the maximum, where the lattice
band bends downward and the LO curve continues to rise.
For example, at $x=8$ the Set B ACCM gives $c_s^2=0.399$,
while the LO result is $0.999$. The sound-speed maximum and
its subsequent decrease follow from the pressure obtained
by matching the normalized energy-density peak and its
high-density limit. Their comparison with lattice QCD
therefore tests the resulting pressure curvature. Set A
retains the same nonmonotonic behavior and shifts the maximum
to larger $x$ and higher $c_s^2$.

For the ACCM, we use the dimensionless density
$\mathcal{N}(x)\equiv n_I/m_\pi^3$ and define
\begin{equation}
\kappa=\left(\frac{f_\pi}{m_\pi}\right)^2
       -2\ell_4^{\mathrm{eff}},
\qquad
\beta=\kappa-4\ell_3^{\mathrm{eff}}.
\end{equation}
Differentiating Eq.~\eqref{eq:P_improved} gives the exact
condensed-phase expression
\begin{align}
\mathcal{N}(x)
&=
4\lambda_{12}x^3+\kappa x-\beta x^{-3}
-4(\lambda_{12}+\ell_3^{\mathrm{eff}})x^{-5},
\nonumber\\
c_s^2
&=\frac{\mathcal{N}(x)}{x\mathcal{N}'(x)},
\qquad x>1,
\label{eq:cs2_improved}
\end{align}
where the prime denotes differentiation with respect to $x$.
Setting the effective coefficients to zero recovers the LO
result~\cite{Carignano:2016lxe}
\begin{equation}
c_{s,\mathrm{LO}}^2
=
\frac{x^4-1}{x^4+3}.
\label{eq:cs2_LO}
\end{equation}
This expression depends only on $x$, which accounts for the
coincidence of the two LO curves. Its monotonic rise toward
unity follows from the asymptotically linear LO density.

The cubic term in the ACCM density gives a different
asymptotic behavior. Expanding Eq.~\eqref{eq:cs2_improved}
at large $\mu_I$ gives
\begin{equation}
c_s^2
=
\frac{1}{3}
+
\frac{f_\pi^2-2\ell_4^{\mathrm{eff}}m_\pi^2}
     {18\lambda_{12}\mu_I^2}
+\mathcal{O}(\mu_I^{-4}).
\label{eq:cs2_high_mu_improved}
\end{equation}
The correction is positive for both input sets, so the
ACCM approaches $1/3$ from above. This behavior can also
be read from $c_s^{-2}=d\ln n_I/d\ln\mu_I$. The effective
power of the density tends to one at LO and to three in
the ACCM. The turnover in the ACCM marks the change from
the initial rise of $c_s^2$ above threshold to its decrease
toward the conformal limit.

For both sets, $\kappa$, $\beta$, $\lambda_{12}$, and
$\lambda_{12}+\ell_3^{\mathrm{eff}}$ are positive.
Equation~\eqref{eq:cs2_improved} then gives
$\mathcal{N}'(x)>0$ and
\begin{align}
x\mathcal{N}'(x)-\mathcal{N}(x)
=&~
8\lambda_{12}x^3+4\beta x^{-3} \nonumber\\
&+24(\lambda_{12}+\ell_3^{\mathrm{eff}})x^{-5}
>0 .
\end{align}
Since $\mathcal{N}(1)=0$, these relations imply
$n_I>0$, $\chi_I>0$, and $0<c_s^2<1$ throughout the
condensed branch of the ACCM. The enhancement above
$1/3$ is thus compatible with mechanical stability
and causality.

\subsection{Polytropic index and scope of the description}

\begin{figure}[bt]
\centering
\includegraphics[width=0.48\textwidth]{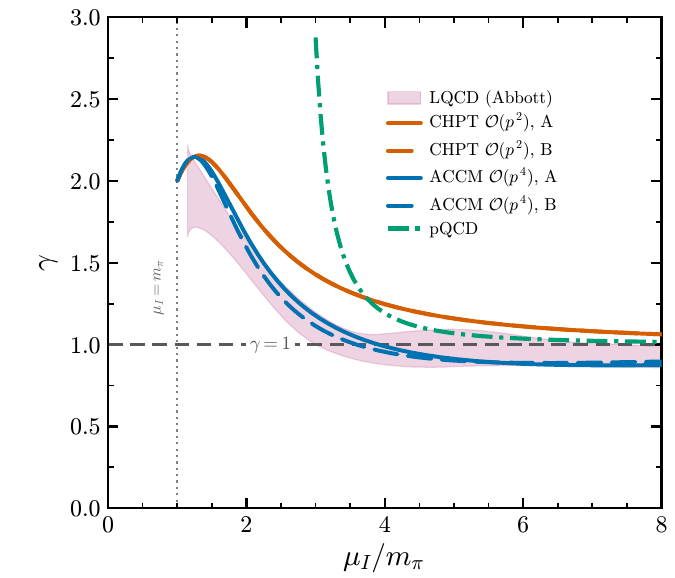}
\caption{Polytropic index $\gamma$ as a function of $\mu_I/m_\pi$
in the pion-condensed phase. Orange and blue curves denote
LO $\chi$PT and the ACCM, respectively, with solid and dashed
curves corresponding to Sets A and B. The LO results for
the two parameter sets coincide. The shaded band represents
the lattice-QCD results of Ref.~\cite{Abbott:2023coj},
and the green dash-dotted curve denotes the pQCD result.
The horizontal gray dashed line indicates the conformal
value $\gamma=1$, while the vertical dotted line marks
the onset of pion condensation at $\mu_I=m_\pi$.}
\label{fig:gamma}
\end{figure}

A complementary characterization of the equation of state
is provided by the polytropic index, defined as
\cite{Annala:2019puf,Wang:2025lwv}
\begin{equation}
\gamma
\equiv
\frac{d\ln P}{d\ln\epsilon}
=
\frac{\epsilon}{P}c_s^2.
\label{eq:gamma_definition}
\end{equation}
Unlike the speed of sound, which probes the local slope
of the equation of state, the polytropic index also
depends explicitly on the pressure-to-energy-density
ratio $P/\epsilon$. It therefore provides additional
information on the density dependence of the equation
of state and its approach to conformal behavior.
The corresponding results are presented in
Fig.~\ref{fig:gamma}.

Near the onset of pion condensation, both LO $\chi$PT
and the ACCM approach $\gamma=2$ from the condensed
phase. This limiting behavior follows from the threshold
scaling $P\propto(\mu_I-m_\pi)^2$ and
$\epsilon\propto\mu_I-m_\pi$.
As the isospin chemical potential increases, both
descriptions exhibit a shallow maximum.
For LO $\chi$PT, the position and height of the
maximum are obtained analytically as
\begin{align}
x_{\max}^{\mathrm{LO}}
&=3^{1/4}\simeq1.316,\\
\gamma_{\max}^{\mathrm{LO}}
&=1+\frac{2}{\sqrt{3}}\simeq2.155.
\end{align}
For the ACCM, the corresponding numerical results are
\begin{align}
(x_{\max},\gamma_{\max})_{\mathrm{A}}
&\simeq(1.261,\,2.147),\\
(x_{\max},\gamma_{\max})_{\mathrm{B}}
&\simeq(1.242,\,2.146).
\end{align}
Relative to LO $\chi$PT, the ACCM shifts the maximum
toward lower chemical potentials while leaving its
height nearly unchanged.
Moreover, despite the pronounced sensitivity of the
normalized energy-density peak to the ratio
$f_\pi/m_\pi$, the polytropic index near its maximum
exhibits only a weak dependence on the pion-sector
inputs.

Beyond the maximum, the differences between the two
descriptions become increasingly pronounced.
For the same pion-sector inputs as those used in the
lattice calculation, the ACCM prediction with Set B
decreases more rapidly than its LO counterpart and
more closely follows the downward trend of the
lattice-QCD band.
In particular, $\gamma$ crosses unity at
$x\simeq3.59$ and subsequently develops a shallow
minimum of $\gamma\simeq0.887$ at $x\simeq6.33$.
The occurrence of $\gamma<1$ is consistent with
the behavior exhibited by the lattice-QCD band
in this region.
The prediction with Set A displays the same qualitative
features, with the crossing shifted to $x\simeq3.91$
and the minimum occurring at $x\simeq7.30$,
where $\gamma\simeq0.873$.
The persistence of these features for both parameter
sets indicates that they are not specific to a
particular choice of pion-sector inputs.
By contrast, the LO result remains above unity
throughout the condensed phase.
The pQCD result also decreases toward unity from
above over the displayed chemical-potential range.

The distinct asymptotic behaviors of the LO and
ACCM results can be understood analytically.
At LO, the polytropic index reduces to
\begin{equation}
\gamma_{\mathrm{LO}}
=
1+\frac{4r}{1+3r^2},
\label{eq:gamma_LO}
\end{equation}
where $r=x^{-4}$.
Its exclusive dependence on the dimensionless
chemical potential $x$ accounts for the coincidence
of the LO curves obtained with Sets A and B.
Since the second term in Eq.~\eqref{eq:gamma_LO}
is positive, $\gamma_{\mathrm{LO}}$ approaches
unity from above.

For the ACCM, combining the high-density expansion
of the pressure in Eq.~\eqref{eq:P_high} with
the thermodynamic relation $\epsilon=\mu_I n_I-P$
and Eq.~\eqref{eq:gamma_definition} yields
\begin{equation}
\gamma_{\mathrm{ACCM}}
=
1-
\frac{
f_\pi^2-2\ell_4^{\mathrm{eff}}m_\pi^2
}{
6\lambda_{12}\mu_I^2
}
+\mathcal{O}(\mu_I^{-4}).
\label{eq:gamma_asymptotic}
\end{equation}
For both parameter sets, the combination
$f_\pi^2-2\ell_4^{\mathrm{eff}}m_\pi^2$ is positive,
implying that the ACCM approaches unity from below.
The same combination controls the positive
leading-order correction to the conformal sound
speed in Eq.~\eqref{eq:cs2_high_mu_improved}.
These complementary asymptotic behaviors originate
from the same high-density expansion of the
equation of state and are consistent with the
thermodynamic identity
\begin{equation}
\frac{d\ln(P/\epsilon)}{d\ln\epsilon}
=
\gamma-1.
\label{eq:gamma_pressure_ratio}
\end{equation}
Consequently, the region with $\gamma<1$ corresponds
to a decreasing ratio $P/\epsilon$ with increasing
energy density, rather than a loss of mechanical
stability. The latter remains ensured by the positive
isospin susceptibility and squared speed of sound
established above.

Although both descriptions yield $\gamma\to1$
at asymptotically large isospin chemical potentials,
their underlying equations of state differ qualitatively.
The LO extrapolation gives $P/\epsilon\to1$ and
$c_s^2\to1$, whereas the ACCM approaches
$P/\epsilon\to1/3$ and $c_s^2\to1/3$.
The limiting value $\gamma=1$ alone is therefore
insufficient to establish conformal behavior.
It is the simultaneous convergence of the
pressure-to-energy-density ratio and the speed of sound
to their respective conformal values that distinguishes
the high-density behavior of the ACCM from that of
LO $\chi$PT.
Nevertheless, neither the nonmonotonic behavior of
the speed of sound nor the crossing of $\gamma=1$
constitutes, by itself, a microscopic signature of
deconfinement or a BEC--BCS crossover.
Establishing such a connection would require
additional observables sensitive to the underlying
degrees of freedom.

Taken together, the results for the isospin density,
energy density, speed of sound, and polytropic index
provide complementary tests of the density dependence
of the equation of state.
A central feature of the present framework is that
all these quantities and their associated thermodynamic
responses are derived consistently from a single
matched pressure, without introducing additional
observable-dependent parameters.
The comparison with lattice QCD using Set B therefore
assesses the predictive capability of the matched
equation of state beyond the observables employed
in its construction, while the results with Set A
quantify the sensitivity to near-physical
pion-sector inputs.

Finally, the theoretical scope of the present
description should be clarified.
The effective coefficients $\ell_3^{\mathrm{eff}}$
and $\ell_4^{\mathrm{eff}}$ are determined by the
matching prescription and should not be identified
directly with the renormalized low-energy constants
of conventional NLO $\chi$PT.
Although the ACCM incorporates operator structures
from the $\mathcal{O}(p^4)$ chiral Lagrangian,
it does not include the one-loop contributions
required for a complete calculation at this order.
Rather, the framework is constructed to connect
the low-density behavior motivated by chiral
effective theory with the leading high-density
behavior constrained by the Stefan--Boltzmann limit.
It does not constitute a systematically controlled
chiral expansion at large isospin chemical potentials,
nor is it intended to reproduce the subleading
perturbative corrections of high-density QCD.
Within this scope, the comparisons with lattice QCD
provide an independent assessment of the
phenomenological extrapolation between the two
limiting regimes.

%%%%%%%%%%%%%%%%%%%%%%%%%%%%%%%%%%%%%%%%
\section{Conclusions}
\label{sec:CONCLUSION}

We have constructed the ACCM as a thermodynamically
consistent phenomenological framework for describing
two-flavor QCD at zero temperature and finite isospin
chemical potential. By incorporating tree-level operator
structures from the $\mathcal{O}(p^4)$ chiral Lagrangian,
the framework preserves the Silver-Blaze property,
the continuous onset of pion condensation at
$\mu_I=m_\pi$, and the leading dilute-BEC scaling,
while recovering the Stefan--Boltzmann limit at
asymptotically large isospin chemical potentials.
The effective coefficients are determined by matching
the leading free-quark asymptotics and preserving
the position and height of the LO reference peak in
the normalized energy density, without fitting the
lattice thermodynamic data. This construction connects
the low-density behavior dictated by chiral symmetry
with the leading high-density behavior of QCD within
a unified equation of state.

For the pion-sector inputs corresponding to the
lattice-QCD calculation (Set B), the ACCM provides
a substantially improved description of the
isospin-density dependence of thermodynamic
observables compared with LO $\chi$PT evaluated
with the same inputs. In particular, the improvement
extends beyond the normalized energy-density peak
used in the matching prescription to the growth of
the isospin density and the density dependence of
the thermodynamic response functions.
The ACCM captures the nonmonotonic behavior of
the squared speed of sound, including a pronounced
maximum above the conformal value $c_s^2=1/3$
and its subsequent decrease, in contrast to the
monotonic LO prediction. It also predicts a crossing
of the polytropic index through unity, followed by
a shallow minimum, consistent with the qualitative
behavior of the lattice-QCD results.
At asymptotically large isospin chemical potentials,
the ACCM simultaneously recovers $P/\epsilon\to1/3$
and $c_s^2\to1/3$, thereby correcting the nonconformal
high-density extrapolation of LO $\chi$PT.
The simultaneous description of these thermodynamically
related observables from a single matched pressure,
without additional observable-dependent parameters,
provides a nontrivial test of the predictive
capability of the framework.

Calculations with near-physical pion-sector inputs
(Set A) preserve the characteristic nonmonotonic
behavior of the speed of sound and the polytropic
index, while yielding a higher normalized
energy-density peak and a larger maximum of
$c_s^2$. The comparison between the two parameter
sets thus distinguishes the sensitivity to
pion-sector inputs from the performance of the
framework against lattice QCD.
Although motivated by the $\mathcal{O}(p^4)$
chiral Lagrangian, the ACCM is not a complete NLO
chiral calculation, and its effective coefficients
should not be identified with the conventional
renormalized low-energy constants.
Within its phenomenological scope, the present
results demonstrate that a compact, asymptotically
constrained extension of LO $\chi$PT can capture
the principal thermodynamic features of QCD at
finite isospin density while respecting the
appropriate low- and high-density limits.
Future lattice calculations and the systematic
inclusion of loop contributions would provide
further constraints on the density dependence
and theoretical uncertainties of the framework.

%%%%%%%%%%%%%%%%%%%%%%%%%%%%%
\section*{Acknowledgments}

The authors thank Feng-Kun Guo for helpful discussions and comments on an earlier version of this article. 
This work is supported by  
the National Natural Science Foundation of China 
(Grants No.~12205093 and 12322502), the Natural Science Foundation of Hunan Province (Grants No.~2026JJ50352 and 2024JJ3004), the Scientific Research Foundation of Hunan Provincial Education Department (Grants No.~25B0432 and No.~25C0302), and the Hunan Province Major
Basic Research Projects (2026JC0006).

\bibliographystyle{aapmrev4-2}  %%y%%  %% longbibliography
\bibliography{Ref}

%\end{CJK*}
\end{document}